\documentclass[%
 reprint,
 superscriptaddress,
 amsmath,amssymb,
 aps,
 pra,
]{revtex4-2}

\usepackage{dcolumn}
\usepackage{bm}
\usepackage{graphicx}

\begin{document}

\title{Restoration of Exceptional-Point Response\\in Dissipatively Coupled Nonlinear Cavities}

\author{Takahiro Uemura}
\affiliation{Department of Physics, Institute of Science Tokyo, 2-12-1 Ookayama, Meguro-ku, Tokyo 152-8551, Japan}
\affiliation{Basic Research Laboratories, NTT Inc., 3-1 Morinosato-Wakamiya, Atsugi-shi, Kanagawa 243-0198, Japan}

\author{Kota Yagi}
\affiliation{Department of Physics, Institute of Science Tokyo, 2-12-1 Ookayama, Meguro-ku, Tokyo 152-8551, Japan}
\affiliation{Basic Research Laboratories, NTT Inc., 3-1 Morinosato-Wakamiya, Atsugi-shi, Kanagawa 243-0198, Japan}

\author{Kenta Takata}
\affiliation{Basic Research Laboratories, NTT Inc., 3-1 Morinosato-Wakamiya, Atsugi-shi, Kanagawa 243-0198, Japan}
\affiliation{Nanophotonics Center, NTT Inc., 3-1 Morinosato-Wakamiya, Atsugi-shi, Kanagawa 243-0198, Japan}

\author{Masaya Notomi}
\affiliation{Department of Physics, Institute of Science Tokyo, 2-12-1 Ookayama, Meguro-ku, Tokyo 152-8551, Japan}
\affiliation{Basic Research Laboratories, NTT Inc., 3-1 Morinosato-Wakamiya, Atsugi-shi, Kanagawa 243-0198, Japan}
\affiliation{Nanophotonics Center, NTT Inc., 3-1 Morinosato-Wakamiya, Atsugi-shi, Kanagawa 243-0198, Japan}
\email{notomi@phys.sci.isct.ac.jp}

\begin{abstract}
  Exceptional points (EPs) in non-Hermitian optics promise singular responses, but EP-enhanced functionalities are readily degraded when symmetry-breaking perturbations lift the underlying degeneracy. We show that gain-saturation nonlinearity enables the recovery of EP responses in dissipatively coupled cavities with broken anti-PT symmetry. For equal gain-saturation coefficients, increasing the gain produces nonlinear bifurcations accompanied by frequency synchronization, phase locking near $\pi/2$, and strongly enhanced eigenvector nonorthogonality, while the state-dependent Hamiltonian approaches an EP asymptotically. We also distinguish this asymptotic mechanism from exact EP formation at finite gain through self-consistent gain compensation. The same nonlinear framework extends to multicavity systems, where bifurcation-assisted synchronization and enhanced nonorthogonality also arise. Our results establish gain saturation as a route to recovering EP-like steady-state signatures without restoring an exact linear degeneracy.
\end{abstract}

\maketitle

\section{Introduction}

Non-Hermitian physics, which describes open systems with gain and loss, gives rise to phenomena that are inaccessible in Hermitian systems~\cite{PhysRevLett.80.5243,ElGanainy2018}. In photonics, engineering gain and loss enables unconventional functionalities such as chiral polarization control and nonreciprocal light transport~\cite{Feng2013,doi:10.1073/pnas.1603318113}. Many of these behaviors are associated with exceptional points (EPs), spectral singularities at which both eigenvalues and eigenvectors coalesce~\cite{Heiss2001,Heiss2012,doi:10.1126/science.aar7709,Takata:21}. Near an EP, eigenvalue splitting exhibits an anomalously enhanced response to infinitesimal perturbations~\cite{Wiersig2014,Duggan2022, Wang2020Petermann}. Such extreme sensitivity underlies promising device applications, including ultrasensitive sensors~\cite{Wiersig2014} and unidirectional lasers~\cite{doi:10.1073/pnas.1603318113}. However, in symmetry-protected implementations, EP formation relies on stringent balance conditions that can be broken by fabrication imperfections in practical devices. Once the EP is lifted, its sharp response is replaced by a smooth crossover, hindering practical applications~\cite{Duggan2022}.

Recently, nonlinear dynamics in non-Hermitian systems have attracted growing attention~\cite{Ge2016,10.1093/nsr/nwac259,PhysRevLett.129.013901,PhysRevLett.130.266901,Roy:21,Ji2023,Fischer2024,Li2024,Ji2025,2nj4-xb25,ji2025twisted}.
Critical exceptional points, commonly defined as EPs of the linearized dynamical operator around a steady state, have been extensively investigated in nonlinear many-body and nonequilibrium systems as signatures of critical response~\cite{PhysRevX.14.021052,zelle2025nonequilibriumordersparametricallydriven,PhysRevLett.131.258302,PhysRevX.10.041009,doi:10.1073/pnas.2010318117,PhysRevX.14.021014,PhysRevLett.122.185301,PhysRevResearch.2.033018,Fruchart2021,mnn4-b298,nakanishi2025continuoustimecrystalspt}. By contrast, in optical systems, nonlinearities have only recently been recognized as a route to reshaping exceptional-point physics through singularities and bifurcations of the steady states themselves, beyond the linear spectral picture~\cite{10.1093/nsr/nwac259,PhysRevLett.130.266901,Benzaouia2022,Ji2023,2nj4-xb25}. Here we focus on this latter class of steady-state singular phenomena.
From this perspective, dissipatively coupled anti-PT-symmetric systems~\cite{Choi2018,doi:10.1126/sciadv.adr8283} are closely related to mutually injected lasers~\cite{siegman1986lasers,1071632,PhysRevA.65.063815}. 
Whereas their linear counterparts exhibit eigenfrequency coalescence at an EP, the corresponding laser systems undergo nonlinear bifurcations associated with frequency synchronization. Importantly, injection locking can maintain synchronization even in the presence of detuning or symmetry breaking~\cite{Takemura2021,10.1143/PTP.79.1069}. 
This raises a practical question: when the linear EP condition is violated by frequency disorder or coupling-phase errors, can gain-saturation nonlinearity recover a sharp EP-like steady-state response? 

We show that gain-saturation nonlinearity restores EP-like steady-state responses in dissipatively coupled cavities with broken anti-PT symmetry. Although perturbations lift the linear EP, increasing the gain induces robust nonlinear bifurcations. Near these bifurcations, the steady states recover EP signatures, including frequency synchronization, phase locking near $\pi/2$, and strong eigenvector nonorthogonality. This recovery persists under a finite linear gain imbalance. We distinguish this asymptotic mechanism from exact EP formation at finite gain through self-consistent gain compensation. The same mechanism extends beyond two-cavity systems to multicavity arrays. By bridging linear EP physics with nonlinear laser dynamics~\cite{Choi2018,PhysRevA.108.023721,PhysRevE.109.014308} and injection locking~\cite{Takemura2021,doi:10.1126/sciadv.adr8283}, our work establishes nonlinearity as an active mechanism for overcoming EP fragility in the steady-state response of realistic optical systems.

\section{Mechanisms of exceptional-point restoration in two-cavity systems}
\label{sec:two_cavity_restoration}

\subsection{General conditions for exceptional-point restoration}
\label{sec:general_two_cavity}

We first introduce a generalized two-cavity model that includes both linear and nonlinear sources of anti-PT-symmetry breaking. For a steady-state amplitude vector $\boldsymbol{a}=[a_1,a_2]^\top$, with $a_j=r_j e^{-i\phi_j}$, the state-dependent Hamiltonian can be written as
\begin{align}
H(\boldsymbol{a})
&=(\bar{\omega}+i\bar{\Gamma})I_2
+
\begin{bmatrix}
\Delta\omega+i\delta\Gamma & -i\kappa e^{i\theta}\\
-i\kappa e^{i\theta} & -\Delta\omega-i\delta\Gamma
\end{bmatrix},
\label{eq:general_two_cavity_hamiltonian}
\end{align}
where $\bar{\omega}:=(\omega_1+\omega_2)/2$, $\Delta\omega:=(\omega_1-\omega_2)/2$, and
\begin{align}
\Gamma_1&:=g_1-\kappa-\beta_1r_1^2,\qquad
\Gamma_2:=g_2-\kappa-\beta_2r_2^2,
\nonumber\\
\bar{\Gamma}&:=\frac{\Gamma_1+\Gamma_2}{2},\qquad
\delta\Gamma:=\frac{\Gamma_1-\Gamma_2}{2}.
\label{eq:general_effective_gains}
\end{align}
We set $g_1=g$ and $g_2=g-\Delta g$, so that $\Delta g$ denotes the linear gain imbalance, and define the net unsaturated gain $\gamma:=g-\kappa$. The coupling phase $\theta$ represents a non-Hermitian off-diagonal perturbation, whereas $\Delta g$ and $\beta_1-\beta_2$ generate linear and nonlinear diagonal contrasts, respectively.

The eigenvalues of Eq.~\eqref{eq:general_two_cavity_hamiltonian} are
\begin{align}
\omega_{\pm}
&=\bar{\omega}+i\bar{\Gamma}\pm\sqrt{\mathcal{D}},
\nonumber\\
\mathcal{D}
&=(\Delta\omega+i\delta\Gamma)^2-\kappa^2e^{2i\theta}.
\label{eq:general_discriminant}
\end{align}
For a self-consistent EP corresponding to a stationary oscillation, the coalesced eigenvalue must be real, requiring $\bar{\Gamma}=0$, and the discriminant must vanish:
\begin{align}
\Delta\omega+i\delta\Gamma
&=s\kappa e^{i\theta},\qquad s=\pm1,
\label{eq:general_ep_condition}\\
\Delta\omega&=s\kappa\cos\theta,
\qquad
\delta\Gamma=s\kappa\sin\theta
=\Delta\omega\tan\theta.
\label{eq:general_ep_components}
\end{align}
At the EP, $\omega_{\mathrm{EP}}=\bar{\omega}$, and the first row of
$[H(\boldsymbol{a})-\omega_{\mathrm{EP}}I_2]\boldsymbol{a}=0$,
together with
$\Delta\omega+i\delta\Gamma=s\kappa e^{i\theta}$,
gives $a_2/a_1=-is$. 
Let $q:=r_1/r_2>0$ and $\Delta\phi:=\phi_2-\phi_1$.
Since
$a_2/a_1=q^{-1}e^{-i\Delta\phi}$,
the coalesced eigenvector satisfies
$q=1$ and $\Delta\phi=s\pi/2$.
The EP conditions can therefore be summarized as
\begin{align}
q=1,
\qquad
\Delta\phi=\frac{s\pi}{2},
\qquad
\kappa_{\mathrm{EP}}=
\left|\frac{\Delta\omega}{\cos\theta}\right|.
\label{eq:general_ep_eigenvector}
\end{align}
Thus, restoration of the EP requires both amplitude matching and quadrature phase locking. Here, the equal-amplitude condition follows from the reciprocal and equal off-diagonal coupling elements assumed in Eq.~\eqref{eq:general_two_cavity_hamiltonian}; for asymmetric or nonreciprocal couplings, the coalesced eigenvector generally has an unequal amplitude ratio.

The stationary relative-phase condition is
\begin{align}
0=-2\Delta\omega+\kappa\left[
q\sin(\Delta\phi+\theta)
+q^{-1}\sin(\Delta\phi-\theta)
\right].
\label{eq:general_stationary_phase}
\end{align}
Setting $q=1$ in Eq.~\eqref{eq:general_stationary_phase} gives
$\sin\Delta\phi=\Delta\omega / (\kappa\cos\theta).$
$q=1$ does not by itself imply quadrature phase locking. However, at the limiting boundary of the phase-locked branch, the saddle-node condition $\partial\dot{\Delta\phi}/\partial\Delta\phi=0$ gives $\cos\Delta\phi=0$ in high-gain limit, thus $\Delta\phi=\pm\pi/2$ holds at the bifurcation point. The detailed phase-reduction analysis is given in Sec.~S3 of the Supplemental Material. 

To determine how the amplitude-matching condition can be reached, we use the stationary amplitude equations $\dot{r}_j=0$ to obtain
\begin{align}
\gamma-\beta_1r_1^2
&=\kappa q^{-1}\cos(\Delta\phi-\theta),
\nonumber\\
\gamma-\Delta g-\beta_2r_2^2
&=\kappa q\cos(\Delta\phi+\theta).
\label{eq:general_stationary_amplitudes}
\end{align}
For compactness, let $c_{\pm}:=\cos(\Delta\phi\pm\theta)$. Eliminating the absolute intensity $r_2^2$ from Eq.~\eqref{eq:general_stationary_amplitudes} gives
\begin{align}
\beta_2\gamma-\beta_1q^2(\gamma-\Delta g)
=\kappa\left(\beta_2q^{-1}c_{-}-\beta_1q^3c_{+}\right).
\label{eq:general_q_equation}
\end{align}
We now write $q=1+\varepsilon$ and retain terms to first order in $\varepsilon$. The amplitude mismatch is then
\begin{align}
\varepsilon
&=\frac{\mathcal{N}_q}{\mathcal{M}_q}+O(\varepsilon^2),
\label{eq:general_epsilon_ratio}\\
\mathcal{N}_q
&=(\beta_2-\beta_1)\gamma+\beta_1\Delta g
-\kappa\left(\beta_2c_{-}-\beta_1c_{+}\right),
\label{eq:general_epsilon_numerator}\\
\mathcal{M}_q
&=2\beta_1(\gamma-\Delta g)
-\kappa\left(\beta_2c_{-}+3\beta_1c_{+}\right).
\label{eq:general_epsilon_denominator}
\end{align}
Equation~\eqref{eq:general_epsilon_ratio} shows that amplitude matching can be obtained in two ways. First, the numerator $\mathcal{N}_q$ can vanish at finite system parameters, giving exact compensation. Second, the magnitude of the denominator $\mathcal{M}_q$ can grow without bound while $\mathcal{N}_q$ remains finite or subleading, giving asymptotic amplitude matching. We examine the asymptotic mechanism first and then turn to the exact-EP restoration mechanism.

\subsection{Asymptotic restoration through gain saturation}

\begin{figure}%
    \centering
    \includegraphics[width=7.2cm]{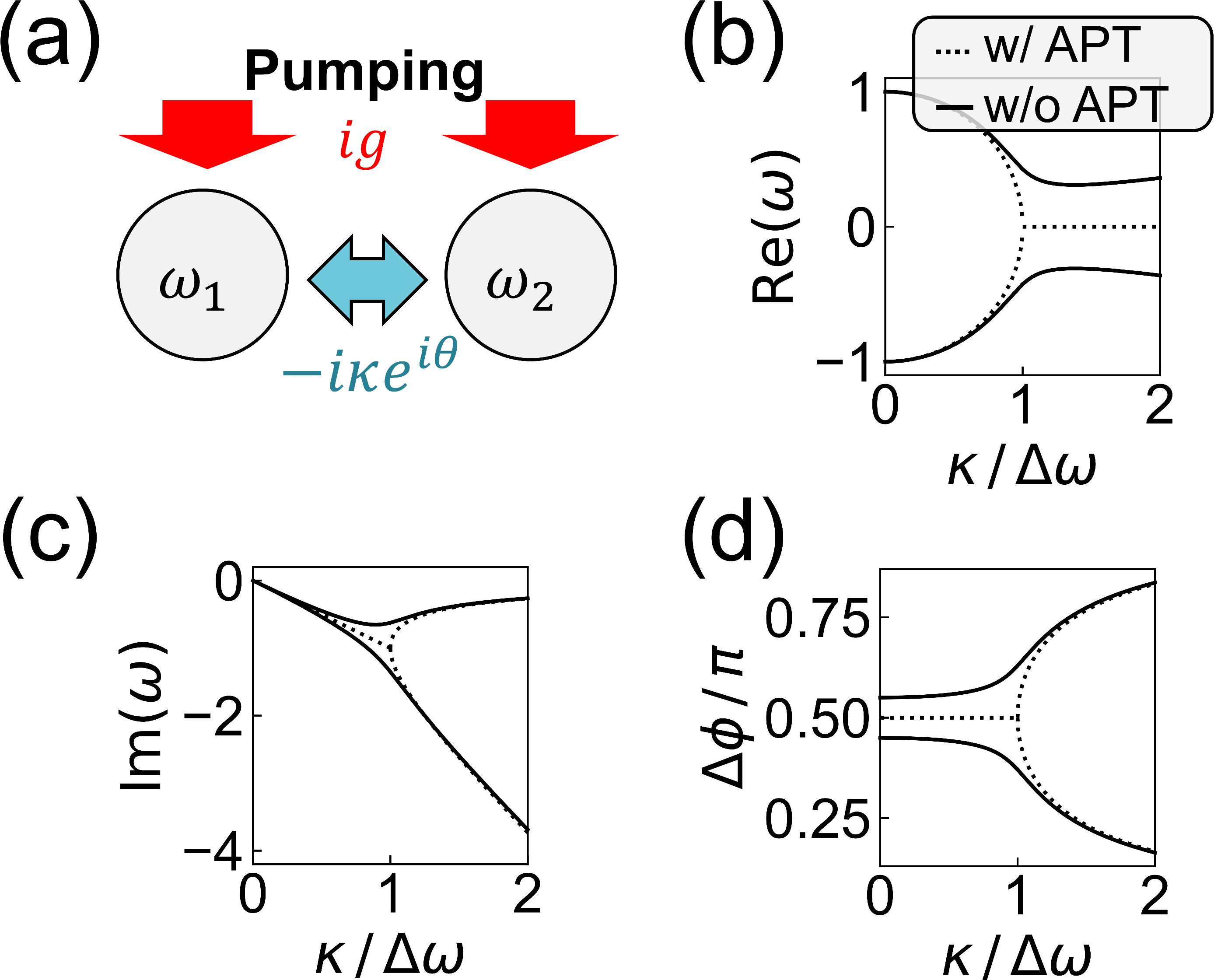}
    \caption{\label{fig_schematic}
      (a) Schematic of the coupled-cavity system. The two cavities are dissipatively coupled with a complex coupling rate $-i\kappa e^{i\theta}$ and have a frequency detuning $\Delta \omega := (\omega_1 - \omega_2)/2$. Gain is applied to both cavities at rate $g$. The gain-saturation effect is modeled by the nonlinear term $f(a_j) = \beta{|a_j|}^2$.
      (b--d) Real and imaginary parts of the eigenvalues and the inter-cavity phase difference of the eigenmodes of the Hamiltonian [Eq.~\eqref{eq:Hamiltonian}] in the linear regime ($\beta=0$, $g=0$), plotted as functions of the coupling strength $\kappa$. The dashed curves denote the anti-PT-symmetric case ($\theta = 0$, $\Delta\omega = 1$), whereas the solid curves represent the symmetry-broken case with detuning $\Delta\omega = 1.0$ and coupling phase $\theta = 0.05\pi$. 
    }
\end{figure}
We first specialize the general model in Eq.~\eqref{eq:general_two_cavity_hamiltonian} to equal linear gains and identical gain-saturation coefficients, $g_1=g_2=g$ and $\beta_1=\beta_2=\beta$, and set $\Delta\omega=1$. Such a system can be implemented, for example, by controlling the coupling phase of waveguide-mediated microring resonators~\cite{Naweed:15} or by exploiting adiabatic elimination via auxiliary cold cavities~\cite{Takemura2021}. The dynamics are described by temporal coupled-mode theory with a simplified gain-saturation model:
\begin{align}
  H(\boldsymbol{a}) &= \begin{bmatrix}
  \omega_1 + i(\gamma - \beta{|a_1|}^2) & -i\kappa e^{i\theta} \\
  -i\kappa e^{i\theta} & \omega_2+i(\gamma - \beta{|a_2|}^2) \\
  \end{bmatrix},
  \nonumber \\
  \label{eq:Hamiltonian}
  &\frac{\mathrm{d}}{\mathrm{d}t} \boldsymbol{a}(t) = -iH(\boldsymbol{a}(t)) \boldsymbol{a}(t)
\end{align}
Gain saturation is modeled by the lowest-order Stuart--Landau nonlinearity $\beta |a_j|^2$; taking $\beta \in \mathbb{R}$ amounts to neglecting the linewidth enhancement factor. The Hamiltonian exhibits anti-PT symmetry for purely imaginary coupling ($\theta = 0$), which is broken for general complex couplings ($\theta \neq 0$). Figure~\ref{fig_schematic}(b--d) illustrates the linear-regime behavior ($\beta=0$, $g=0$) as a function of the coupling strength $\kappa$. When anti-PT symmetry is preserved ($\theta = 0$, dashed curves), an EP occurs at the coupling strength $\kappa = |\Delta\omega|$, characterized by eigenvalue coalescence and rigid $\pi/2$ phase locking between the cavities. By contrast, the symmetry-breaking phase shift $\theta =0.05\pi$ (solid curves) lifts the EP. Consequently, the eigenvalues separate and the sharp EP response is lifted in the linear system.

\begin{figure*}%
    \centering
    \includegraphics[width=12cm]{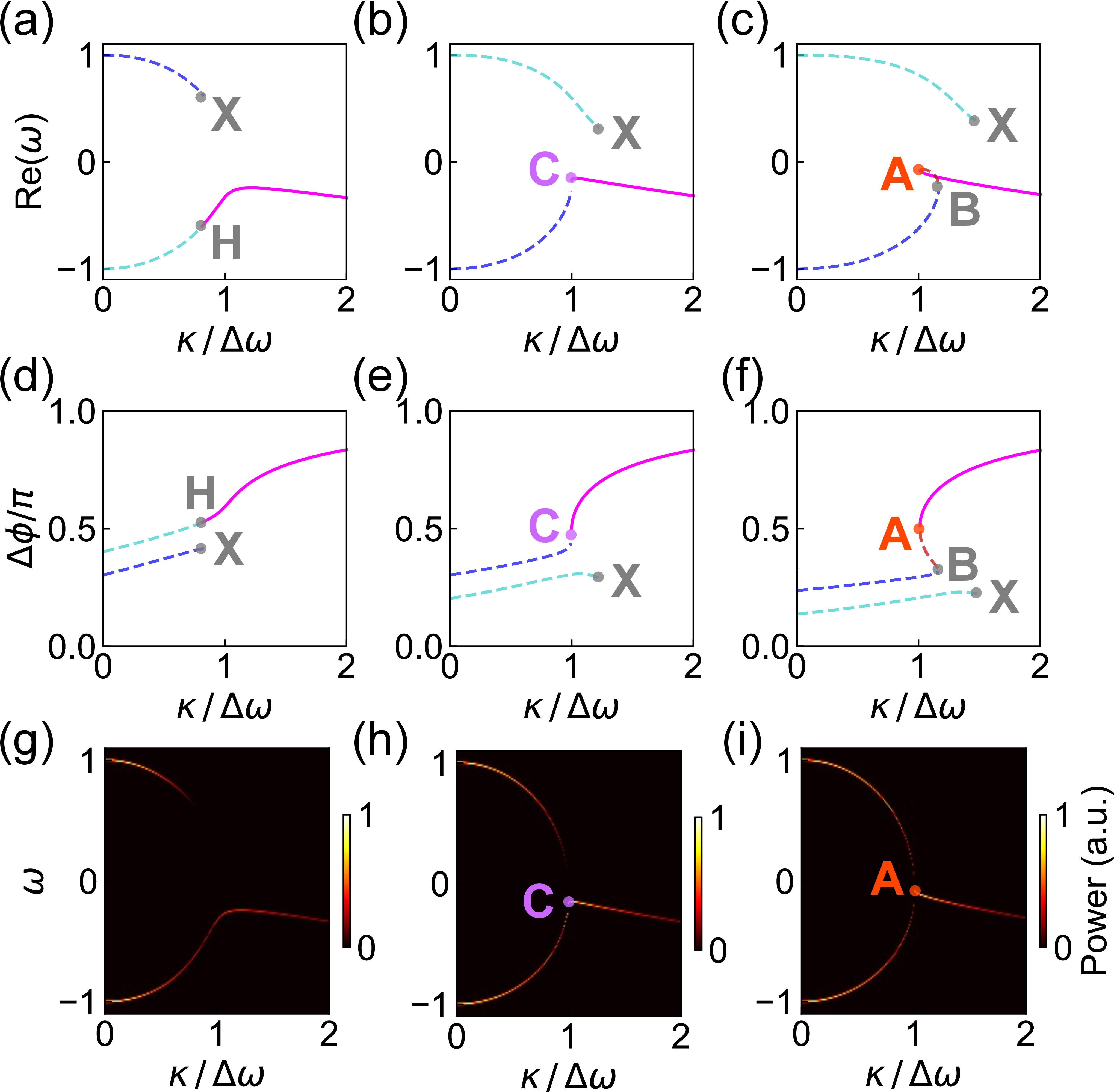}
    \caption{\label{fig_2cavity_equilibrium}
    Recovery of a sharp steady-state response via gain-saturation nonlinearity.  
    (a--c) Equilibrium oscillation frequency as a function of $\kappa$ for different gain values, $g / \Delta\omega = 1,\, 1.96,\, 3$. 
    (d--f) Phase difference between the two cavities in the corresponding equilibrium states. Solid and dashed curves denote stable and unstable equilibria, respectively. The labels H denote Hopf bifurcations, and the labels X denote the points at which the oscillation amplitude vanishes. A, B, and C denote the bifurcation points discussed in the text.
    (g--i) Fourier spectra computed from the simulated time traces.
    }
\end{figure*}
\begin{figure}%
    \centering
    \includegraphics[width=7.6cm]{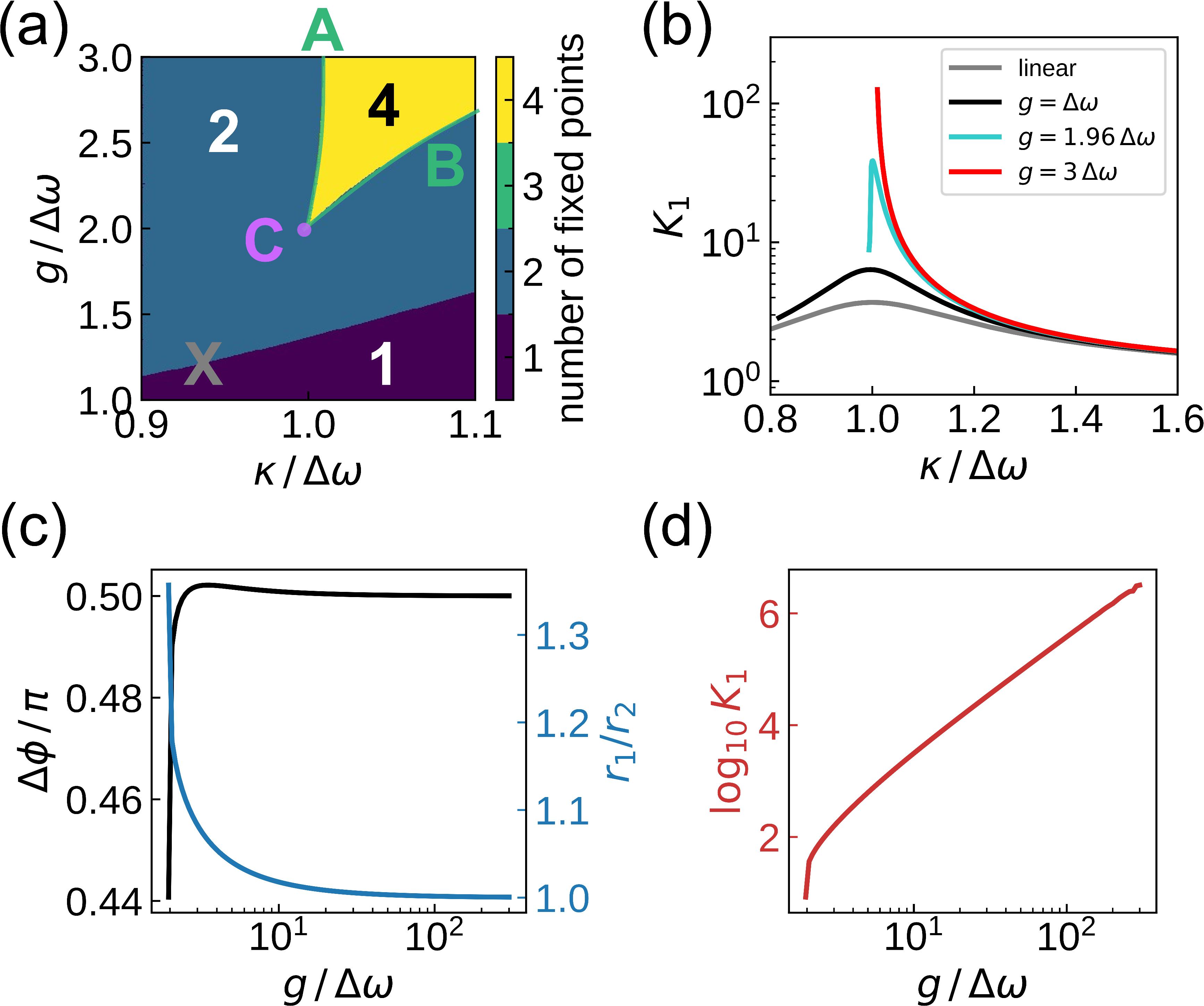}
    \caption{\label{fig_2cavity_steady}
    Steady-state response around the bifurcation.
    (a) Phase diagram in the $(\kappa,g)$ parameter space. The numbers inside the colored regions indicate the number of fixed-point solutions. The green curves labeled A and B denote the trajectories of the corresponding bifurcation points as the gain is varied. On trajectories A and B, the number of fixed-point solutions is three. Point C $(\kappa=1.0, g=1.96)$ is a cusp point at which these bifurcation trajectories meet.
    (b) Petermann factor $K_1$ of the synchronized state shown in Fig.~\ref{fig_2cavity_equilibrium}(c), plotted as a function of $\kappa$ for different gain values $g / \Delta\omega = 0,\, 1,\, 1.96,\, 3$. The gray curve corresponds to the linear system ($g=0$). 
    (c) Inter-cavity phase difference $\Delta\phi$, amplitude ratio $r_1/r_2$ along locus A as the gain $g$ is increased.
    (d) Petermann factor $K_1$ along locus A as $g$ increases.
    }
\end{figure}

When gain-saturation nonlinearity is taken into account ($\beta = 10^{-3}$), the system can no longer be treated as a linear eigenvalue problem. Throughout the nonlinear simulations of the two-cavity system in Figs.~\ref{fig_2cavity_equilibrium} and~\ref{fig_2cavity_steady}, we set the detuning to $\Delta\omega = 1.0$ and the symmetry-breaking phase shift to $\theta = 0.05\pi$. To describe oscillations at a real common frequency $\omega$, we write $a_j(t)=r_j(t)e^{-i[\omega t+\phi_j(t)]}$. Substituting this form into Eq.~\eqref{eq:Hamiltonian} gives
\begin{align}
  \label{eq:amplitude_phase}
\frac{\mathrm{d} r_j}{\mathrm{d} t} &= \bigl(\gamma - \beta r_j^2\bigr) r_j - \kappa r_{\tilde{j}} \cos(\phi_j - \phi_{\tilde{j}} + \theta), \nonumber\\
\frac{\mathrm{d} \phi_j}{\mathrm{d} t} &= \omega_j - \omega + \kappa \frac{r_{\tilde{j}}}{r_j} \sin(\phi_j - \phi_{\tilde{j}} + \theta)
\end{align}
where $j=1,2$ and $\tilde{j}=3-j$. Steady states satisfy $\dot r_j=\dot\phi_j=0$, equivalently $H(\boldsymbol{a}_{\mathrm{ss}})\boldsymbol{a}_{\mathrm{ss}}=\omega\boldsymbol{a}_{\mathrm{ss}}$, where $\boldsymbol{a}_{\mathrm{ss}}$ denotes the time-independent amplitude vector in the rotating frame.
Figures~\ref{fig_2cavity_equilibrium}(a--c) show the equilibrium frequencies, whereas Figs.~\ref{fig_2cavity_equilibrium}(d--f) show the phase difference between the two cavities. 
The local stability of each branch is determined separately from the eigenvalues of the nonlinear Jacobian, which is generally distinct from the state-dependent Hamiltonian $H(\boldsymbol{a}_{\mathrm{ss}})$; see Secs.~S1 and S2 of the Supplemental Material. Moreover, because below-threshold solutions do not correspond to physically relevant lasing states, only lasing solutions are shown. In Figs.~\ref{fig_2cavity_equilibrium}(a--f), solid and dashed curves denote stable and unstable lasing equilibria, respectively. For each gain considered, the magenta solid curve represents the only stable fixed-point branch, which corresponds to a frequency-synchronized state.
For relatively small gain [Figs.~\ref{fig_2cavity_equilibrium}(a,d)], the lifted EP appears only as a smooth crossover in the equilibrium frequency, with no EP-like divergent slope, as in the perturbed linear system [solid curves in Fig.~\ref{fig_schematic}(b--d)]. However, when the gain is increased to $g/\Delta\omega = 1.96$ [Figs.~\ref{fig_2cavity_equilibrium}(b,e)], a bifurcation point C appears in the frequency curve. Upon further increasing the gain to $g/\Delta\omega = 3$, point C splits into two separate bifurcation points, A and B, as shown in Figs.~\ref{fig_2cavity_equilibrium}(c,f). Since the two branches meeting at B are both unstable, only the bifurcations at C and A are reflected in the frequency-synchronization behavior observed in the time-domain simulations. 

The Fourier spectra computed from the simulated time traces [Figs.~\ref{fig_2cavity_equilibrium}(g--i)] provide a dynamical counterpart to these equilibrium branches (see Sec.~S5 of the Supplemental Material). At $g/\Delta\omega=1.96$ and $3$, the two dominant frequency components merge at bifurcation points C and A, respectively [Figs.~\ref{fig_2cavity_equilibrium}(h,i)]. Beyond these points, the resulting single spectral peak follows the stable synchronized branches represented by the magenta solid curves in Figs.~\ref{fig_2cavity_equilibrium}(b,c).
On the smaller-$\kappa$ side of point A, no stable fixed point exists, and the dynamics settle into a limit cycle; the two dominant peaks in the spectra originate from this self-pulsing motion. By contrast, the stable branch on the larger-$\kappa$ side of point A corresponds to a frequency-synchronized fixed point, as indicated by the merged spectral peak in Fig.~\ref{fig_2cavity_equilibrium}(i). Along this synchronized branch, the oscillation frequency $\omega$ decreases with increasing $\kappa$, as follows from the stationary phase equations in Eq.~\ref{eq:amplitude_phase}. For the present branch, $\theta>0$ and $\Delta\phi$ lies slightly above $\pi/2$, so the coupling-induced contributions to the two cavity frequencies no longer cancel and produce the observed downward shift.

At the observable bifurcation point A, the inter-cavity phase difference approaches $\pi/2$ [Fig.~\ref{fig_2cavity_equilibrium}(f)]. Together with the merging of the Fourier spectra in Fig.~\ref{fig_2cavity_equilibrium}(i), this indicates that the lifted linear crossover evolves into a sharp transition point between a frequency-synchronized fixed point and a desynchronized self-pulsing regime. This near-$\pi/2$ phase locking closely reproduces the characteristic phase relation of the anti-PT-symmetric EP, although the symmetry of the underlying Hamiltonian is broken. It thus provides a clear EP-like signature of the observable nonlinear bifurcation at point A, while the accompanying eigenvector nonorthogonality must be evaluated separately using the state-dependent Hamiltonian, as discussed below.

To investigate how the EP-like response at bifurcation point A evolves with increasing gain, we first trace the bifurcation points in the $(\kappa,g)$ plane, as shown in Fig.~\ref{fig_2cavity_steady}(a). The curves labeled A and B trace the corresponding bifurcation points as the gain is varied and meet at the cusp point C. In particular, locus A marks the boundary of the stable frequency-synchronized fixed-point branch. For $g/\Delta\omega=3$, the intersection with locus A identifies the bifurcation point A shown in Figs.~\ref{fig_2cavity_equilibrium}(c,f). By contrast, the branches meeting at locus B are both unstable.

We next examine the eigenvector nonorthogonality of the steady-state Hamiltonian near locus A for several values of the gain.
To characterize the steady-state nonorthogonality, at each equilibrium we evaluate $H_L:=H(\boldsymbol{a}_{\mathrm{ss}})$ and calculate its left and right eigenvectors, $\langle L_i|$ and $|R_i\rangle$, satisfying $\langle L_i|H_L=\lambda_i\langle L_i|$ and $H_L|R_i\rangle=\lambda_i|R_i\rangle$, respectively. We then quantify the nonorthogonality using the Petermann factor~\cite{PhysRevResearch.5.033042}, defined as
\begin{align}
K_i = \frac{\langle L_i | L_i \rangle \langle R_i | R_i \rangle}{|\langle L_i | R_i \rangle|^2}.
\end{align}
Figure~\ref{fig_2cavity_steady}(b) then plots $K_1$ for the synchronized state, namely the stable branch connected to A. In the linear system (gray curve), perturbations lift the EP and keep the nonorthogonality modest. When gain-saturation nonlinearity is included, the enhancement of $K_1$ develops progressively with increasing gain. For relatively small gain, $g/\Delta\omega=1$ (black curve), $K_1$ shows only a slight increase compared with the linear case. As the gain approaches the cusp value, $g/\Delta\omega\simeq 1.96$ (cyan curve), $K_1$ increases sharply near bifurcation point C. For larger gain, $g/\Delta\omega=3$ (red curve), the enhancement becomes more pronounced at bifurcation point A. This behavior indicates that gain saturation dynamically rebalances the intracavity amplitudes and narrows the splitting between the nonlinear steady-state mode frequencies, driving them toward coalescence and thereby enhancing the steady-state nonorthogonality.

Figures~\ref{fig_2cavity_steady}(c) and (d) show the evolution of the steady-state response along locus A as the gain is increased. Remarkably, the phase difference rapidly approaches $\pi/2$, while the Petermann factor $K_1$ increases sharply even for a modest increase in gain. These results demonstrate that pronounced EP-like signatures emerge already at finite gain, well before the high-gain limit is reached.
To understand this behavior, we consider the equal-gain, equal-saturation system, $\Delta g=0$ and $\beta_1=\beta_2=\beta$. Eqs.~\eqref{eq:general_epsilon_numerator} and~\eqref{eq:general_epsilon_denominator} reduce to $\mathcal{N}_q=-2\beta\kappa\sin\Delta\phi\sin\theta$ and $\mathcal{M}_q=2\beta\gamma+O(1)$. Consequently,
\begin{align}
\varepsilon
=-\frac{\kappa\sin\Delta\phi\sin\theta}{\gamma}
+O(\gamma^{-2}),
\label{eq:symmetric_high_gain_epsilon}
\end{align}
so the growing denominator drives $r_1/r_2\to1$ as $\gamma\to\infty$. Although complete coalescence is unattainable at any finite gain in this model when $\theta\neq0$, the state-dependent steady-state Hamiltonian asymptotically approaches an EP despite the persistent symmetry-breaking coupling phase, accompanied by $\Delta\phi\to\pi/2$ and a diverging Petermann factor, as supported by the phase-reduction analysis in Sec.~S3 of the Supplemental Material.
In systems whose Hamiltonians possess PT symmetry, it has been theoretically shown that a lasing mode originating from the PT-broken phase can approach an EP through gain saturation~\cite{Ge2016}. In contrast, the present system lacks anti-PT symmetry already in the linear regime, and the corresponding linear EP is lifted. Nevertheless, gain saturation drives the state-dependent Hamiltonian asymptotically toward an EP, with pronounced EP-like signatures emerging near the synchronization boundary even at finite gain.

We next test the robustness of the asymptotic mechanism against a finite linear gain imbalance, while retaining equal saturation coefficients, $\beta_1=\beta_2=\beta$. Detailed derivations are given in Sec.~S3 of the Supplemental Material.

\begin{figure}[htbp]%
    \centering
    \includegraphics[width=0.95\linewidth]{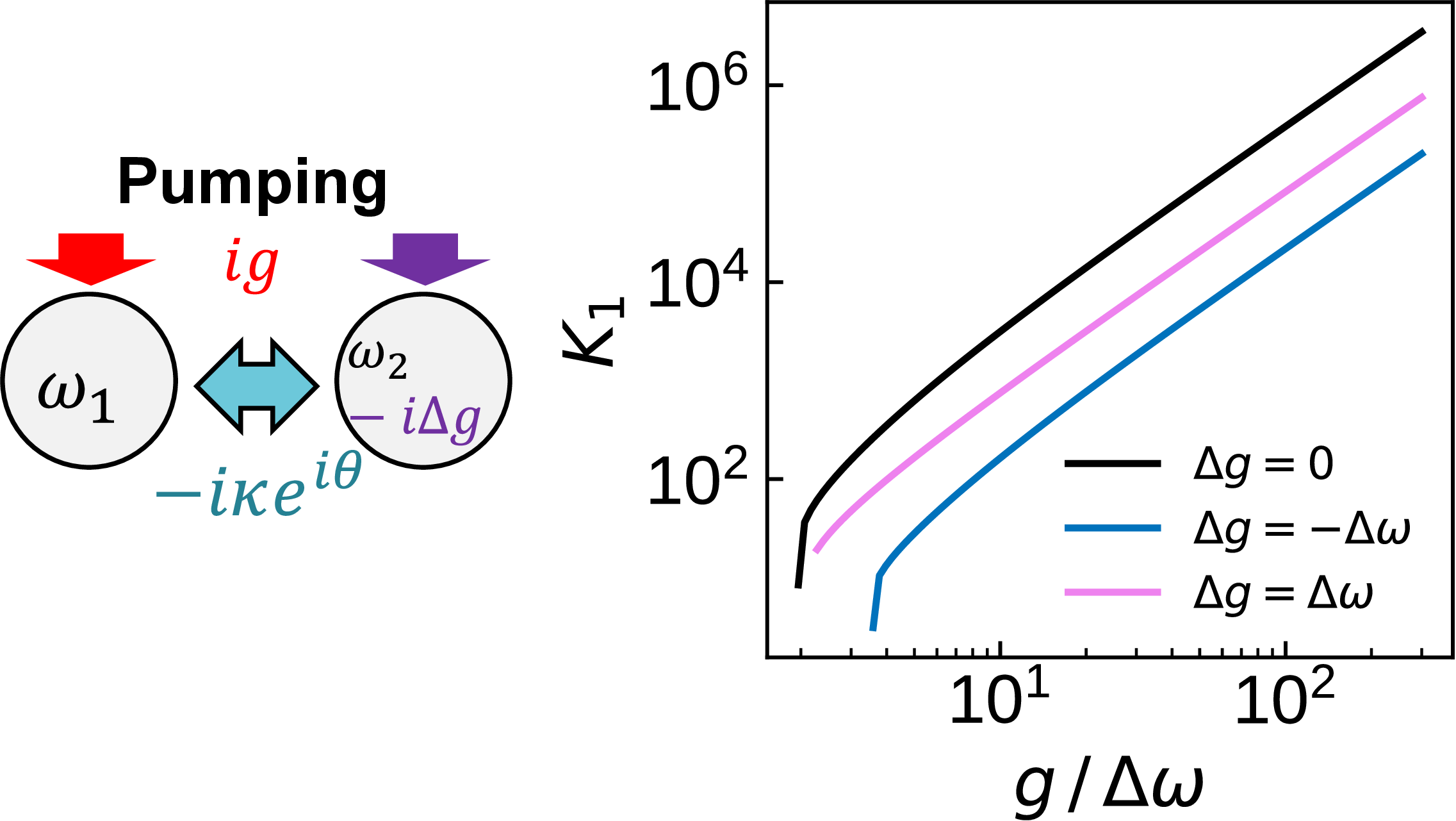}
    \caption{\label{fig_gain_imbalance}
    Asymptotic recovery of the EP response in the presence of a finite linear gain imbalance. The left panel illustrates the two-cavity system with $g_1=g$ and $g_2=g-\Delta g$. The right panel shows the Petermann factor $K_1$ of the stable synchronized state at the bifurcation point A, plotted as a function of $g/\Delta\omega$ for $\Delta g=0$, $-\Delta\omega$, and $+\Delta\omega$, with $\theta=0.05\pi$. 
    }
\end{figure}

For $\Delta g\neq0$, Eqs.~\eqref{eq:general_epsilon_numerator} and~\eqref{eq:general_epsilon_denominator} give
\begin{align}
\varepsilon
=\frac{\Delta g-2\kappa\sin\Delta\phi\sin\theta}{2\gamma}
+O(\gamma^{-2}).
\label{eq:equal_beta_high_gain_epsilon}
\end{align}
For a generic fixed $\Delta g$, the numerator remains finite whereas the denominator grows with $\gamma$, and hence $r_1/r_2\to1$ in the high-gain limit. In the numerical solutions shown here, the bifurcation point A persists and the synchronized state remains stable. The right panel of Fig.~\ref{fig_gain_imbalance} shows the Petermann factor $K_1$ of the synchronized state at bifurcation point A for $\Delta g = 0$, $-\Delta\omega$, and $+\Delta\omega$. All three curves show a similar divergence of $K_1$, while the relative phase approaches $\pi/2$; consequently, the state-dependent Hamiltonian approaches the EP asymptotically.

\subsection{Comparison with exact EP restoration through gain compensation}

The asymptotic restoration discussed in the previous section should be distinguished from exact EP formation through self-consistent adjustment of the saturated gains, as previously demonstrated in nonlinear EP lasers~\cite{Benzaouia2022}. To clarify this distinction, we examine the latter mechanism within the same theoretical framework. In contrast to asymptotic amplitude matching through the growing denominator, exact EP restoration requires the numerator in Eq.~\eqref{eq:general_epsilon_ratio} to vanish. 
In fact, even without relying on gain-saturation nonlinearity, an exact EP can be restored by tuning the parameters so that the numerator in Eq.~\eqref{eq:equal_beta_high_gain_epsilon} vanishes. For example, in the system with $\Delta g\neq 0$ discussed in the previous section, the numerator in Eq.~\eqref{eq:equal_beta_high_gain_epsilon} can vanish exactly. At the EP, Eq.~\eqref{eq:general_ep_components} and $\Delta\phi=s\pi/2$ reduce this condition to
\begin{align}
\Delta g=2\Delta\omega\tan\theta.
\label{eq:equal_beta_exact_condition}
\end{align}
At this point, the Petermann factor diverges regardless of the gain value.
Thus, a precisely chosen linear gain contrast can restore an exact EP at finite gain, even in the corresponding linear Hamiltonian.

\begin{figure}[htbp]%
    \centering
    \includegraphics[width=\linewidth]{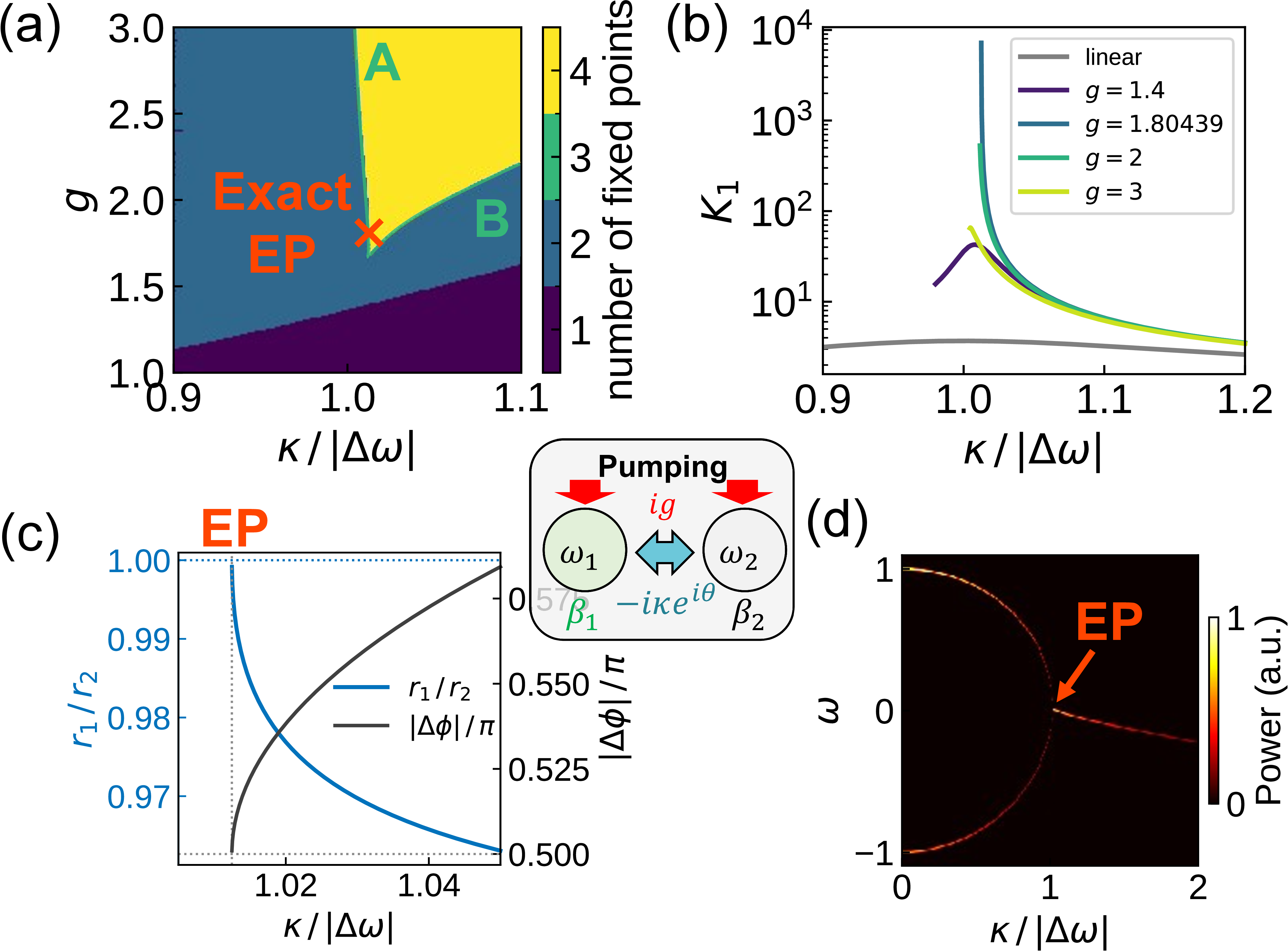}
    \caption{\label{fig_unequal_saturation}
    Finite-gain exact EP generated by unequal gain-saturation coefficients $\beta_1\neq\beta_2$. The parameters are $\Delta\omega=-1$, $\theta=0.05\pi$, $\Delta g=0$, $\beta_1=1.5\times10^{-3}$, and $\beta_2=1.0\times10^{-3}$. The numerical prediction is $(\kappa_{\mathrm{EP}},g_{\mathrm{EP}})=(1.012465\ldots,1.804387\ldots)$. (a) Number of fixed points in the $(\kappa,g)$ plane. The orange cross marks the exact nonlinear EP, which lies on the fixed-point bifurcation set separating the regions labeled A. (b) Petermann factor $K_1$ as a function of $\kappa/|\Delta\omega|$ for the linear system and for several pump gains. (c) Amplitude ratio $r_1/r_2$ and relative phase magnitude $|\Delta\phi|/\pi$ along the stable-side equilibrium branch terminating at the exact EP for $g=g_{\mathrm{EP}}$. The dotted lines indicate the exact-EP conditions $r_1/r_2=1$, $|\Delta\phi|/\pi=1/2$, and $\kappa=\kappa_{\mathrm{EP}}$ calculated from the analytic expressions in Sec.~S4 of the Supplemental Material. (d) Fourier power spectrum obtained by time-domain integration at $g= g_{\mathrm{EP}}$. 
    }
\end{figure}

When the gain-saturation coefficients are unequal ($\beta_1\neq\beta_2$), the two terms in Eq.~\eqref{eq:general_epsilon_ratio} have the leading high-gain behavior $\mathcal{N}_q=(\beta_2-\beta_1)\gamma+O(1)$ and $\mathcal{M}_q=2\beta_1\gamma+O(1)$. Hence the numerator grows together with the denominator, and increasing the gain alone does not enforce amplitude matching. Indeed, the dominant balance of Eq.~\eqref{eq:general_q_equation} gives $r_1/r_2\to\sqrt{\beta_2/\beta_1}\neq1$ as $g\to\infty$.

An exact EP can nevertheless be obtained from the numerator-zero condition. Substituting $\Delta\phi=s\pi/2$ and $s\kappa_{\mathrm{EP}}\sin\theta=\Delta\omega\tan\theta$ into $\mathcal{N}_q=0$ gives
\begin{align}
(\beta_2-\beta_1)\gamma_{\mathrm{EP}}
+\beta_1\Delta g
-(\beta_1+\beta_2)\Delta\omega\tan\theta=0,
\label{eq:unequal_beta_exact_condition}
\end{align}
or equivalently
\begin{align}
\gamma_{\mathrm{EP}}
=\frac{\beta_1\Delta g-(\beta_1+\beta_2)\Delta\omega\tan\theta}
{\beta_1-\beta_2}.
\label{eq:unequal_beta_gamma_ep}
\end{align}
Because the nonlinear diagonal contrast varies with the intracavity intensity, this condition can be met self-consistently at a particular finite pump strength. The equivalent expressions for the EP intensity and pump gain are derived in Sec.~S4 of the Supplemental Material.

Figure~\ref{fig_unequal_saturation}(a) shows that the resulting exact EP lies on trajectory A. At the same point, the Petermann factor becomes singular [Fig.~\ref{fig_unequal_saturation}(b)], while the stable-side equilibrium branch terminates at a state with equal amplitudes and quadrature phase locking [Fig.~\ref{fig_unequal_saturation}(c)]. The coalescence of the Fourier branches in Fig.~\ref{fig_unequal_saturation}(d) confirms that this Hamiltonian singularity coincides with frequency synchronization in the nonlinear dynamics. In the rotating frame used here, $\bar{\omega}=0$; consistent with $\omega_{\mathrm{EP}}=\bar{\omega}$, the synchronized frequency is therefore $\omega=0$. The underlying mechanism of exact EP formation through self-consistent gain compensation is closely related to that of Ref.~\cite{Benzaouia2022}. Here, however, the exact EP emerges at a specific pump strength through unequal gain-saturation coefficients, even in the presence of broken anti-PT symmetry.

Together, the two mechanisms establish a picture of EP restoration in the two-cavity system. A finite linear gain imbalance is tolerated through asymptotic saturation-induced amplitude matching, whereas exact cancellation of the effective diagonal contrast can restore an exact EP at finite parameters, either by fine-tuning the linear gain imbalance or through nonlinear self-consistent compensation with unequal saturation coefficients. 

\section{Extension to three-cavity systems}

\subsection{Bifurcation-assisted synchronization and nonorthogonality enhancement in a three-cavity system}

\begin{figure*}[htbp]%
    \centering
    \includegraphics[width=0.85\textwidth]{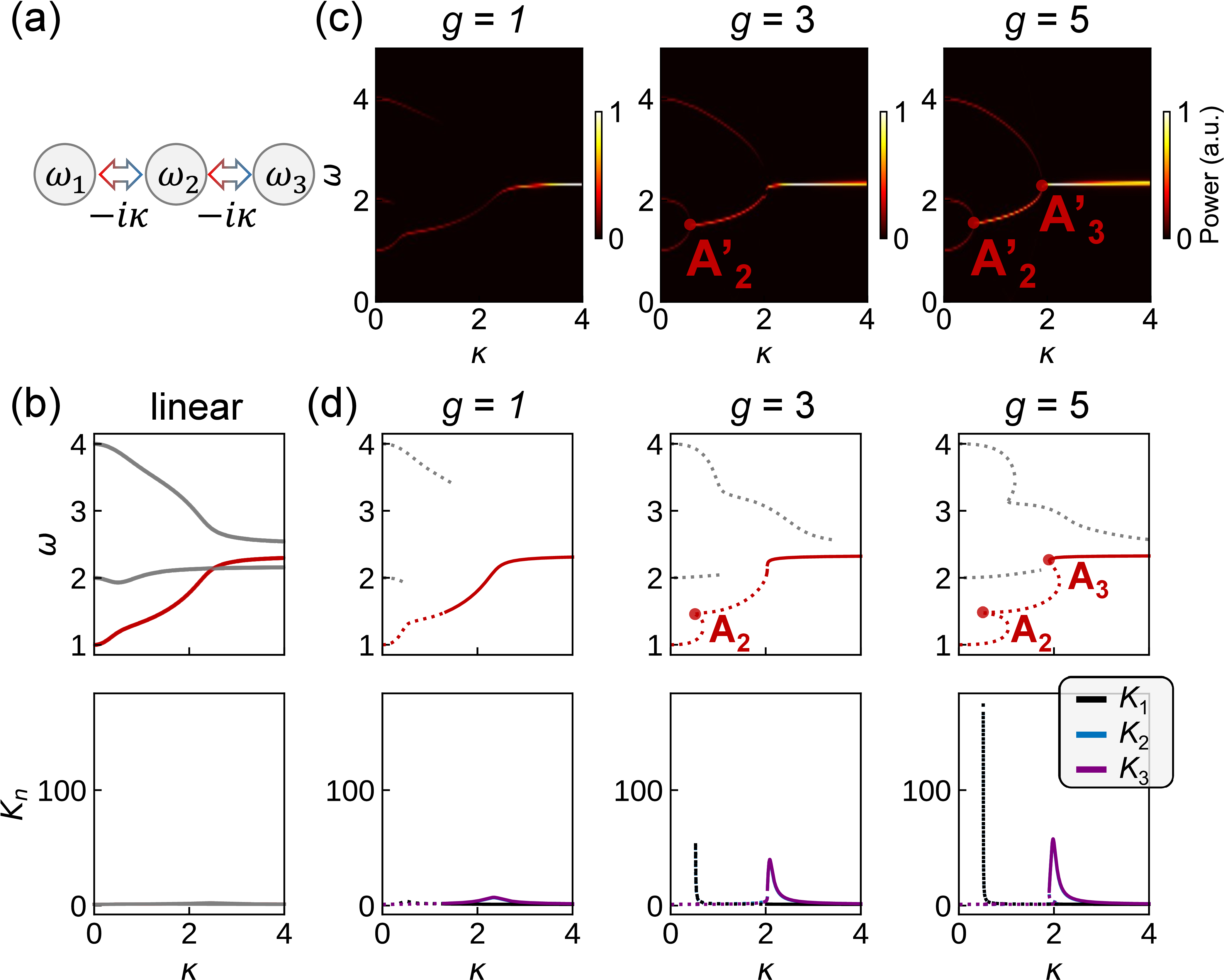}
    \caption{\label{fig_3cavity_fixed_points}
      Bifurcation-assisted synchronization and nonorthogonality enhancement in a three-cavity system.
      (a) Schematic diagram of the dissipatively coupled three-cavity system.
      (b) Linear eigenvalue trajectories and Petermann factors of the corresponding linear Hamiltonian. The red curve denotes the minimum-loss branch.
      (c) Fourier spectra computed from time-domain numerical integration for three representative gain values: $g = 1$, $g = 3$, and $g = 5$. The spectral branches labeled $A'_2$ and $A'_3$ indicate the emergence of partial and complete frequency synchronization, respectively. 
      (d) Upper panels: nonlinear equilibrium branches plotted as functions of the coupling parameter $\kappa$. Solid and dashed curves denote locally stable and unstable steady states, respectively. Bifurcation points A$_2$ and A$_3$ emerge at intermediate and higher gain values. Lower panels: Petermann factors $K_n$ evaluated on the same equilibrium branches. Here, $K_1$, $K_2$, and $K_3$ correspond to the three eigenmodes of the state-dependent Hamiltonian $H(\boldsymbol{a}_{\mathrm{ss}})$, labeled by $n=1,2,3$ in ascending order of the real parts of their eigenvalues at $\kappa=4$. 
      }
\end{figure*}

This gain-saturation-mediated recovery is not limited to two-cavity systems. To demonstrate the generality of this behavior, we extend our analysis to a three-cavity dissipatively coupled system, as illustrated in Fig.~\ref{fig_3cavity_fixed_points}(a). Here, we focus on the asymptotic amplitude-matching mechanism, with equal linear gains and equal saturation coefficients across the three cavities. 
The dynamics are governed by
$\frac{\mathrm{d} \boldsymbol{a}}{\mathrm{d} t} = -iH(\boldsymbol{a}) \boldsymbol{a},
\quad \boldsymbol{a} = [a_1,a_2,a_3]^\top. $
We decompose the Hamiltonian as
\begin{align}
H &= H_0 + i(g I_3 - H_{\mathrm{nl}}), \nonumber\\
H_0 &=
\begin{bmatrix}
\omega_1- i\kappa & -i\kappa & 0 \\
-i\kappa & \omega_2 - i2\kappa & -i\kappa \\
0 & -i\kappa & \omega_3 - i\kappa
\end{bmatrix}, \nonumber\\
H_{\mathrm{nl}} &= \beta \, \mathrm{diag}\bigl(|a_1|^2, |a_2|^2, |a_3|^2\bigr).
\end{align}
The diagonal loss terms in $H_0$ account for dissipative coupling loss, whereas the uniform gain $g$ and gain saturation are included through $i(gI_3-H_{\mathrm{nl}})$.

We choose well-separated cavity frequencies, $(\omega_1,\omega_2,\omega_3)=(1,2,4)$, so that the corresponding linear system does not host an EP. As shown in the linear reference panel of Fig.~\ref{fig_3cavity_fixed_points}(b), direct diagonalization of the linear Hamiltonian shows no eigenfrequency coalescence for any $\kappa$. Consequently, the Petermann factors of the linear reference states remain finite, and the linear system exhibits only smooth, nonsingular behavior.

The situation changes once gain saturation is introduced. For a general three-cavity state $a_j=r_j e^{-i\phi_j}$ ($j=1,2,3$), the nonlinear dynamics are
\begin{align}
\frac{\mathrm{d}r_1}{\mathrm{d}t} &= (g - \kappa - \beta r_1^2)r_1 - \kappa r_2 \cos(\phi_2 - \phi_1), \\
\frac{\mathrm{d}r_2}{\mathrm{d}t} &= (g - 2\kappa - \beta r_2^2)r_2 - \kappa r_1 \cos(\phi_1 - \phi_2) \nonumber\\
&\quad - \kappa r_3 \cos(\phi_3 - \phi_2), \\
\frac{\mathrm{d}r_3}{\mathrm{d}t} &= (g - \kappa - \beta r_3^2)r_3 - \kappa r_2 \cos(\phi_2 - \phi_3),
\end{align}
with phase dynamics
\begin{align}
\frac{\mathrm{d}\phi_1}{\mathrm{d}t} &= \omega_1 - \kappa \frac{r_2}{r_1}\sin(\phi_2 - \phi_1), \\
\frac{\mathrm{d}\phi_2}{\mathrm{d}t} &= \omega_2 - \kappa\left(\frac{r_1}{r_2}\sin(\phi_1 - \phi_2) + \frac{r_3}{r_2}\sin(\phi_3 - \phi_2 )\right), \\
\frac{\mathrm{d}\phi_3}{\mathrm{d}t} &= \omega_3 - \kappa \frac{r_2}{r_3}\sin(\phi_2 - \phi_3).
\end{align}
We first discuss the Fourier spectra in Fig.~\ref{fig_3cavity_fixed_points}(c), which directly show how the oscillation frequencies reorganize as the gain is increased. At low gain ($g=1$), the three cavities exhibit distinct spectral features reflecting their individual detunings. 
The spectral weight associated with the two higher-loss branches vanishes once the dissipative coupling $\kappa$ becomes sufficiently large, because these branches do not reach the lasing threshold. At intermediate gain ($g=3$), a partial-synchronization branch $A'_2$ appears: the spectral components associated mainly with cavities 1 and 2 approach each other and form a partially frequency-locked response, while cavity 3 remains desynchronized. At higher gain ($g=5$), a second branch $A'_3$ appears, where the remaining spectral components merge and all three cavities oscillate at a single common frequency. Thus, the time-domain simulations indicate a sequential route from desynchronization to partial frequency locking and finally to complete frequency synchronization.

We next examine the equilibrium landscape in Fig.~\ref{fig_3cavity_fixed_points}(d) to identify the fixed-point bifurcations underlying these spectral branches. The steady states are obtained from $\dot r_j=0$ and $\mathrm{d}(\phi_j-\phi_k)/\mathrm{d}t=0$, and their local stability is determined from the corresponding Jacobian eigenvalues. At low gain, the fixed-point branches vary smoothly with $\kappa$. When the gain is increased to $g=3$, bifurcation point A$_2$ appears at intermediate coupling. This bifurcation captures the formation of a pairwise, EP(2)-like coalescence between two of the three modes, but the relevant branch is locally unstable. Consequently, the spectral feature $A'_2$ should not be identified quantitatively with the equilibrium bifurcation A$_2$. At $g=5$, a second bifurcation point A$_3$ emerges at larger $\kappa$. In contrast to A$_2$, the synchronized state born at A$_3$ is a stable fixed point in the rotating frame, or equivalently a phase-locked limit cycle in the laboratory frame. Therefore, the complete-synchronization feature $A'_3$ in the Fourier spectrum coincides with equilibrium bifurcation A$_3$, and its oscillation frequency agrees with the merged Fourier peak.

The recovery of EP-like nonorthogonality is also observed in this three-cavity system. Figure~\ref{fig_3cavity_fixed_points}(d) (lower panels) shows the Petermann factors evaluated from the state-dependent Hamiltonian $H(\boldsymbol{a}_{\mathrm{ss}})$ on the nonlinear equilibrium branches. At $g=1$, the Petermann factors remain modest throughout the plotted range, consistent with the absence of a linear EP. As the gain increases, pronounced peaks in $K_n$ develop near A$_2$ and A$_3$. Importantly, the enhancement is not a trivial collective divergence of all three modes at once. Instead, the unstable branches reveal a stepwise mechanism in which two modes first form an EP(2)-like pair and their real frequencies coalesce; the stable synchronized branch is established when the last relevant pair coalesces at A$_3$. At this stage, only the modes participating in the final pairwise coalescence become strongly nonorthogonal, as reflected by the sharply enhanced Petermann factors, whereas the remaining mode need not share the same state. Upon a further increase in gain, the system can evolve toward a more ordered state in which all cavities share a common synchronized motion. This sequential connection of EP-like pairings provides a nontrivial route to multicavity synchronization and distinguishes the nonlinear mechanism from a simple simultaneous coalescence of all modes.

\subsection{OAM restoration in an all-to-all coupled three-cavity geometry}

\begin{figure*}[htbp]%
    \centering
    \includegraphics[width=0.95\textwidth]{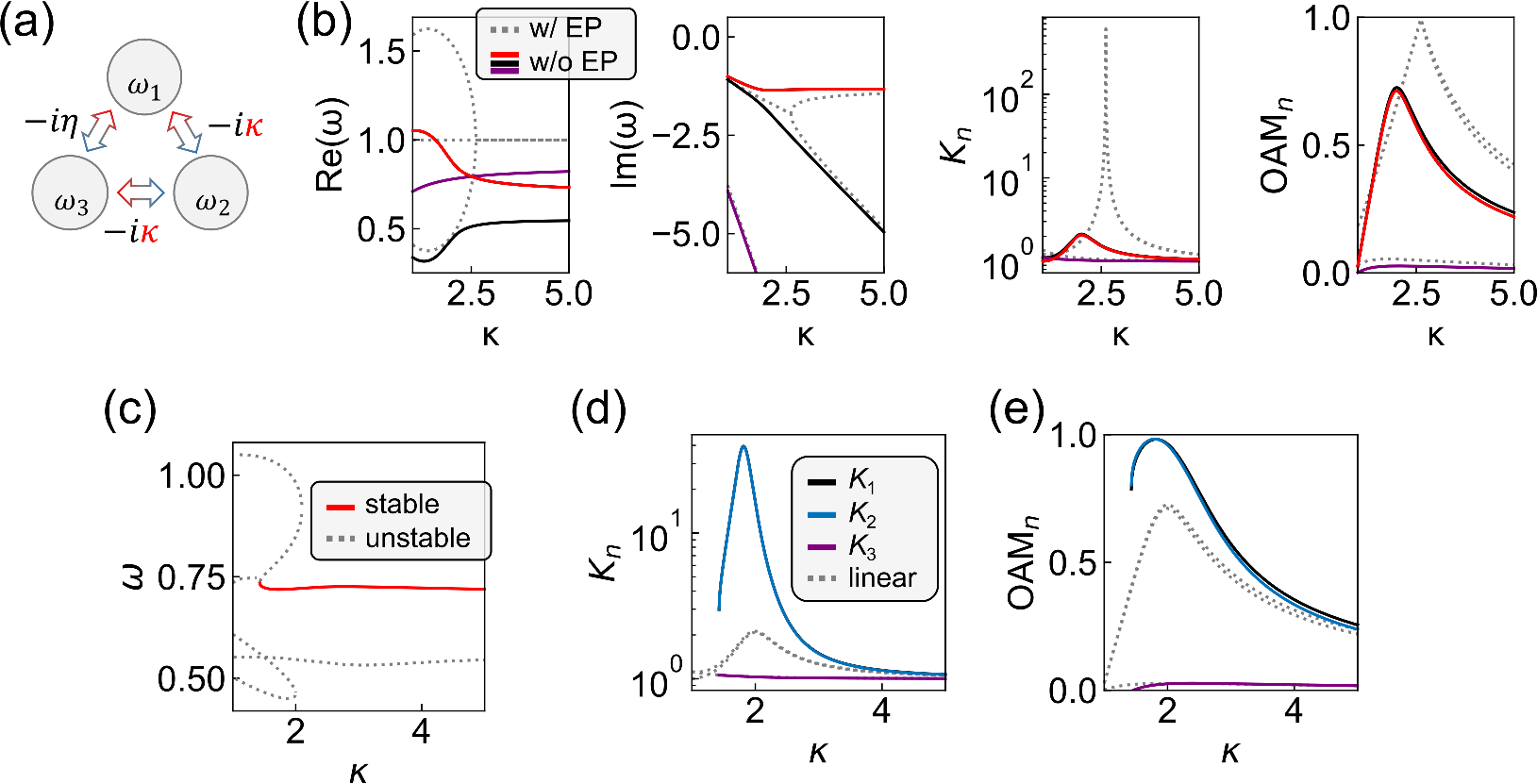}
    \caption{\label{fig_3cavity_oam}
      OAM restoration near the nonlinear bifurcation point.
      (a) Schematic of the system with dissipative couplings, where $\kappa_{12}=\kappa_{23}=\kappa$ and $\kappa_{31}=\eta$.
      (b) Complex eigenvalue trajectories, Petermann factors, and OAM values for two linear reference cases: the ideal EP-hosting case (gray dotted curves) and the detuning-perturbed case (solid curves). The minimum-loss branch in the perturbed case is highlighted in red.
      (c) Nonlinear equilibrium branches of the oscillation frequency $\omega$ versus $\kappa$. The values of $\kappa_{12}$, $\kappa_{23}$, and $\kappa_{31}=\eta$ are the same as those in the detuning-perturbed case in (b).
      Solid and dashed curves denote stable and unstable equilibria, respectively.
      (d) Petermann factors evaluated on the nonlinear equilibria. Here, \(K_1\), \(K_2\), and \(K_3\) correspond to the three eigenmodes of the state-dependent Hamiltonian \(H(\boldsymbol{a}_{\mathrm{ss}})\), labeled by \(n=1,2,3\) in ascending order of the real parts of their eigenvalues at $\kappa=5$. The gray dotted curves denote the linear reference case with the same detuning and coupling parameters.
      (e) OAM evaluated on the nonlinear equilibria.
      }
\end{figure*}

As a representative observable associated with nonorthogonal steady states in multimode resonator networks, we next focus on orbital angular momentum (OAM). In coupled-cavity systems with three or more sites, the phase texture of a steady-state mode can carry a finite circulation, which is naturally quantified by an OAM-like order parameter in the discrete angular-momentum basis~\cite{Yagi2026}.

We consider the three-cavity geometry shown in Fig.~\ref{fig_3cavity_oam}(a). In contrast to the chain geometry in Fig.~\ref{fig_3cavity_fixed_points}(a), all links are purely imaginary dissipative couplings. The couplings on bonds 1--2 and 2--3 are equal, whereas the coupling on bond 3--1 has a different strength. This arrangement allows an EP to emerge along the trajectory in $\kappa$-parameter space.

\begin{equation}
\kappa_{12}=\kappa_{23}=\kappa,
\qquad
\kappa_{31}=\eta.
\end{equation}
Including gain saturation, the effective nonlinear Hamiltonian is
\begin{align}
H(\boldsymbol{a})&=
\begin{bmatrix}
\omega_1-i(\kappa+\eta) & -i\kappa & -i\eta \\
-i\kappa & \omega_2-i2\kappa & -i\kappa \\
-i\eta & -i\kappa & \omega_3-i(\kappa+\eta)
\end{bmatrix} \nonumber\\
&\quad +i(gI_3 - \beta\,\mathrm{diag}(|a_1|^2,|a_2|^2,|a_3|^2)),
\end{align}
with representative parameters $\eta=1$, $\beta=10^{-3}$.
For each mode $n$, the OAM is evaluated from the right eigenvector $|\psi_n\rangle$ of $H(\boldsymbol{a})$ as
\begin{equation}
\mathrm{OAM}_n=\frac{|\langle u_{+1}|\psi_n\rangle|^2-|\langle u_{-1}|\psi_n\rangle|^2}{\|\psi_n\|^2},
\end{equation}
where
\begin{equation}
|u_{\pm1}\rangle=\frac{1}{\sqrt{3}}\left[1,e^{\pm i2\pi/3},e^{\pm i4\pi/3}\right]^\top.
\end{equation}

Figure~\ref{fig_3cavity_oam}(b) compares the complex eigenvalue structure, Petermann factors, and OAM for two linear reference cases: an ideal EP-hosting case, $\boldsymbol{\omega}=(0,1,2)$, and a detuning-perturbed case, $\boldsymbol{\omega}=(0,1,1.1)$, in which the EP is lifted. In the ideal EP case, modal coalescence produces the expected singular response: two Petermann factors $K_n$ diverge, while $|\mathrm{OAM}_n|$ approaches unity. In the perturbed linear system, both $K_n$ and OAM are reduced, reflecting the lifted EP and weaker nonorthogonality.

When gain saturation is included, the equilibrium manifold reorganizes as shown in Fig.~\ref{fig_3cavity_oam}(c). The branch corresponding to the minimum-loss mode becomes the unique stable solution in the synchronized regime, and the associated Petermann factor and OAM are shown in Figs.~\ref{fig_3cavity_oam}(d,e). Near the branch-end bifurcation point, two $|\mathrm{OAM}_n|$ values rise close to unity, indicating that the nonlinear steady state recovers the chiral OAM texture characteristic of the ideal EP rather than producing only a modest enhancement. This restoration survives the coupling-strength asymmetry ($\kappa_{31}\neq\kappa_{12}=\kappa_{23}$), showing that equal gain and saturation-driven amplitude rebalancing can reconstruct non-Hermitian steady-state features beyond perfectly symmetric lattices. 
Although Ref.~\cite{ji2025twisted} also exploits nonlinear non-Hermitian physics and enhanced OAM, its mechanism is based on gain/loss contrast with real couplings. By contrast, the present dissipatively coupled setup not only restores the OAM texture but also clarifies how the underlying EP-like singular structure is recovered and how this recovery is connected to nonlinear dynamics, including bifurcation-assisted synchronization.
The nonlinear steady state analyzed here is also confirmed directly in the time domain: numerical integration converges to the same OAM-carrying equilibrium (see Sec.~S5 of the Supplemental Material).

\section{Discussion}
This work demonstrates that gain saturation can recover exceptional-point responses in dissipatively coupled cavity systems even when the underlying linear EP is lifted by explicit symmetry breaking. When the saturation coefficients are equal, increasing the gain suppresses the relative amplitude mismatch, and the state-dependent Hamiltonian approaches an EP at the limiting boundary of the synchronized branch. This mechanism remains effective in the presence of a finite linear gain imbalance and produces nonlinear bifurcations accompanied by frequency synchronization, phase locking near $\pi/2$, and strongly enhanced mode nonorthogonality. Remarkably, the latter two signatures emerge even with a modest increase in gain, without requiring the high-gain limit. For comparison, we also examine exact restoration through compensation of the effective diagonal contrast. Although such compensation can in principle be imposed by precisely tuning the linear gain imbalance, unequal gain-saturation coefficients allow it to be reached self-consistently at a particular finite pump strength, producing an exact nonlinear EP.
We further demonstrate related bifurcation-assisted synchronization and nonorthogonality enhancement in three-cavity systems, establishing that the nonlinear restoration framework is not restricted to two-cavity geometries.
In the chain geometry, the multicavity response is organized by sequential EP(2)-like pairings rather than by a single simultaneous coalescence of all modes. This point is nontrivial from the viewpoint of laser synchronization: the system can first form unstable pairwise frequency coalescences and then stabilize when the final relevant pair coalesces, while the Petermann-factor enhancement remains concentrated in a subset of modes. Further gain can subsequently drive the system toward a more fully ordered synchronized state involving all cavities.
The all-to-all geometry further shows that the restored nonorthogonality is not merely a spectral diagnostic: it can reconstruct the nearly chiral OAM texture associated with the ideal EP, even after the corresponding linear EP is lifted. Thus, the dissipatively coupled platform provides a setting in which EP-like singularity restoration, nonlinear bifurcation dynamics, synchronization, and OAM recovery can be understood within a single framework.

These results provide a perspective in which nonlinear systems can recover sharp steady-state responses either by approaching the EP condition asymptotically or by satisfying it self-consistently at a finite pump strength. Our findings suggest that nonlinearities inherently present in realistic optical platforms can be harnessed as active resources for overcoming the fragility of EP-inspired functionalities, without requiring the unperturbed linear system to remain precisely tuned to an EP.

\begin{acknowledgments}
  We acknowledge fruitful discussions with Masaya Arahata and Ryo Hanai.
  This work was supported by the Japan Society for the Promotion of Science (Grant Nos. JP20H05641, JP21K14551, 24K01377, 24H02232, 24H00400 and JPMJSP2180).
\end{acknowledgments}

\section*{Data Availability}
The data supporting this study are available from the corresponding author upon reasonable request.


\bibliography{reference}

\end{document}